\documentclass[letterpaper]{article}

\usepackage[T1]{fontenc}
\usepackage{graphicx}
\usepackage{bm}
\usepackage[dvipsnames]{xcolor}
\usepackage[normalem]{ulem}
\usepackage{siunitx}
\usepackage{enumitem}
\setlist{nolistsep}

\usepackage{geometry}
\usepackage{setspace}

\usepackage[super,comma,sort&compress]{natbib}

\usepackage{graphicx}
\usepackage{float}
\newfloat{scheme}{htbp}{los}
\floatname{scheme}{Scheme}
\floatname{chart}{Chart}
\newfloat{graph}{htbp}{loh}

\usepackage{chemformula}
\usepackage[version = 4]{mhchem}

\usepackage{authblk}
\author[1]{Robert A. Campbell}
\author[2]{Ziye Zhuang}
\author[2]{Ali Mohraz}
\author[1]{Safa Jamali*}
\affil[1]{Department of Mechanical and Industrial Engineering, Northeastern University, Boston, MA 02115, USA}
\affil[2]{Department of Chemical and Biomolecular Engineering, University of California, Irvine, CA 92697, USA}

\title{A network-based framework for inclusion-driven mechanical strengthening in particulate gels}
\date{*Email: s.jamali@northeastern.edu}

\usepackage{hyperref}
\hypersetup{colorlinks=true,linkcolor=blue,citecolor=blue,urlcolor=blue}
\begin{document}

\maketitle

\begin{abstract}
Adding a small amount of a second phase is one of the oldest routes to strengthening a material. In particulate gels, however, attractive inclusions can either stiffen or soften the network, and the network features that decide between the two remain unresolved. Here, we combine particle-resolved network analysis with rheology of bimodal depletion gels at a fixed total particle volume fraction of 0.20 and a small-to-large diameter ratio of approximately 1:2. Comparing the full contact network with the small-particle subgraph left behind when large particles are removed, we follow how edge-betweenness centrality (EBC) redistributes between the two. Large particles act as topological shortcuts and carry the highest EBC bonds. The difference lies in what is left without them. At low inclusion content, near the observed modulus maximum, the shortcuts are local: the small-particle matrix stays connected, high EBC bonds re-emerge within a few contacts of the removed inclusions, and connected pairs need only a few additional contacts. At equal small and large particle volume fractions, the shortcuts are global, the remaining matrix fragments, and paths between the surviving pairs grow by tens of contacts. Across all mixed compositions, the cycle structure of the small-particle matrix alone, quantified by its first Betti number, follows the measured elastic modulus. In other words, inclusions reinforce a gel when the matrix they bridge has redundant paths of its own. While static graph connectivity is not itself a measure of load sharing, these results provide a network-based framework for inclusion-driven strengthening in amorphous particulate materials.
\end{abstract}


\bigskip

Adding a small amount of a second substance to a material is a well-known route to mechanical strengthening. A classic example is precipitation hardening in metallic alloys,\cite{Ardell1985} where fine second-phase particles impede dislocation motion and raise the yield strength. In these systems, dislocation theory directly links particle size, spacing, and volume fraction to bulk strength, providing a quantitative framework that connects composition and microstructure to mechanics across length scales. As such, practitioners can design and predict bulk properties from the composition of the system. Similar multiscale relationships are much harder to define for disordered, amorphous, and semicrystalline materials that lack a regular lattice. Nonetheless, inclusion-based strengthening is also commonly used in these soft matter systems,\cite{Jiang2025} and the same question arises for gels assembled from nanocrystals, where depletion and linker-mediated attractions are now used to build networks with tunable structure and properties.\cite{SaezCabezas2018,SaezCabezas2020,Sherman2021,Green2022}

In low-density particulate gels, several studies have shown that size-asymmetric inclusions influence both structure and mechanics. Adding large, repulsive, non-Brownian inclusions to a colloidal gel alters its assembly, increasing the effective volume fraction and introducing a secondary length scale that competes with the cluster size.\cite{JiangSeto2023} These structural changes can also produce flow-switched mechanical bistability, where prolonged moderate shear liquefies the system into globular clusters while fast shear produces a yield stress.\cite{Jiang2022} These findings led to a ``filler-removal protocol'' for controlling composite gel mechanics, based on the increase in interphase pressure and the inclusion-driven frustration of the gel matrix.\cite{Jiang2025} However, this picture also appears to depend on particle size. Above the gel regime, at $\phi \geq 0.6$, small inclusions of similar size to the primary particles have a large effect on mechanics, beyond the continuum prediction.\cite{FerreiroCordova2022} The unique role of moderately size-asymmetric inclusions is also supported by previous work on biphasic mixtures as a function of inclusion fraction. There, moving from the inclusion to the bimodal regime takes the system from a mechanically weakened gel, where non-interacting inclusions increase the localization length and decrease mean-field contacts, to a mechanically enhanced glass, where a larger localization length strengthens caging.\cite{Jia2018}

In contrast, attractive inclusions, which behave more like lattice defects than fillers, are far less studied. In our recent work, we showed that colloidal bonds with high edge-betweenness centrality (EBC) play an outsized role in both the elastic and plastic mechanics of colloidal gels.\cite{Campbell2026_mirror} In attractive bimodal systems, size-asymmetric contacts preferentially take on these structural roles.\cite{Campbell2026_mirror, Zhuang2026_bimodalJoR} Overall, adding a second particle size weakens these gels,\cite{Campbell2026_size} with one exception. When only a small fraction of inclusions is introduced at the same total volume fraction, the gel maintains a higher stiffness than the other bimodal gels.\cite{Zhuang2026_bimodalJoR} This suggests that moderately size-asymmetric attractive inclusions may activate a hidden, network-based strengthening mechanism, loosely analogous to alloying in crystalline materials. However, a structure--property framework for this process is still missing.

Several structural descriptors have been successful in dense systems, including the free-volume\cite{Cohen1959,Spaepen1977} and soft-spot\cite{Lerner2016,Mizuno2017} density in molecular glasses and jamming in dense particulate suspensions.\cite{Liu1998,OHern2003,Wyart2005} Models built around other mesoscale features have also been successful. Examples include shear transformation zones (STZs), where transient clusters of $\sim$10--100 atoms undergo cooperative, localized inelastic rearrangements,\cite{Argon1979,FalkLanger1998} and elastoplastic models, where localized plastic events behave like Eshelby inclusions and interact through long-range anisotropic stress fields to produce shear banding and avalanches of plastic deformation.\cite{Nicolas2018} However, extending these methods to the dilute regime is not trivial. The highly fractal structure of gels, with a tenuous backbone and marginal elasticity, makes their mechanics far more dependent on bending, rupture, and interactions among multiscale features than in their denser counterparts.\cite{Rocklin2021,Whitaker2019,Nabizadeh2024,mangal2023topological,Bantawa2023} A more promising route is network analysis, which is commonly used for polymer materials\cite{Broedersz2014} and jammed and granular systems\cite{Papadopoulos2018,KollmerDaniels2019,Bassett2015,Papadopoulos2016} and has recently been extended to colloidal gels.\cite{Smith2024,Mangal2024,Nabizadeh2024,Campbell2026_mirror}

Similar to jammed systems, where a sub-network of force chains can set bulk rigidity,\cite{Cates1998,Bi2011,KollmerDaniels2019} a subset of network bonds can be used to predict the bulk response of dilute particulate gels. Athermal quasistatic simulations of colloidal gels have shown that yielding is not spatially uniform and concentrates in stress-localized regions well before global failure.\cite{Colombo2014} Several topological measures, including persistent homology and Euler characteristic descriptors, have also been used to characterize force-chain structure in granular materials\cite{Giusti2016} and the dynamics of particulate networks under shear.\cite{SmithZavala2021,Smith2024} Among these, betweenness centrality (also known as geodesic centrality) has emerged as a particularly useful predictor of material resilience and failure. Kollmer and Daniels showed that the betweenness centrality of a contact predicts the force it carries in granular packings,\cite{KollmerDaniels2019} and Berthier, Porter, and Daniels showed that geodesic edge betweenness forecasts where disordered lattices fail.\cite{Berthier2019_PNAS} We have since used network centrality to map the resilience and rigidity of attractive colloidal gels.\cite{Nabizadeh2024} In colloidal gels, the EBC of bonds in the quiescent network has been used to directly predict yielding and microplastic events.\cite{mangal2023topological,Mangal2024} In both monodisperse and bimodal systems, the bonds with the highest EBC in the quiescent network tend to carry the mechanical response and are the most likely to deform during yielding.\cite{Campbell2026_mirror}

In this work, we ask what attractive large particle inclusions do to this sub-network of high EBC bonds and, more importantly, what is left of it when the inclusions are taken away. By comparing the EBC distributions of the full network and of the small-particle subnetwork, we show that inclusions act as topological shortcuts that can enhance the elastic properties of a colloidal gel. These shortcuts also shape the long-range organization of the network, so that high EBC values remain concentrated in their vicinity even after the inclusion contacts are removed. For a small number of large particles, the shortcuts are local and effectively produce a reinforced double backbone: one backbone that passes through heterotypic large--small bonds, and a fallback network that maintains bulk connectivity through small--small contacts alone. As the fraction of large particles increases, the shortcuts become global. The small-particle regions of the network become more tortuous, lose their ability to form a stable backbone, and the elastic response weakens. We further show that the bulk mechanics can be described by the loop structure of the small-particle matrix alone, without tracking where EBC localizes. In other words, an inclusion strengthens a gel only when the network can survive without it. These results provide a network-based framework for the role of inclusions in the mechanics of dilute particulate networks.

\section{Results and Discussion}

\begin{figure*} [th!]
 \centering
 \includegraphics[width=0.6\textwidth]{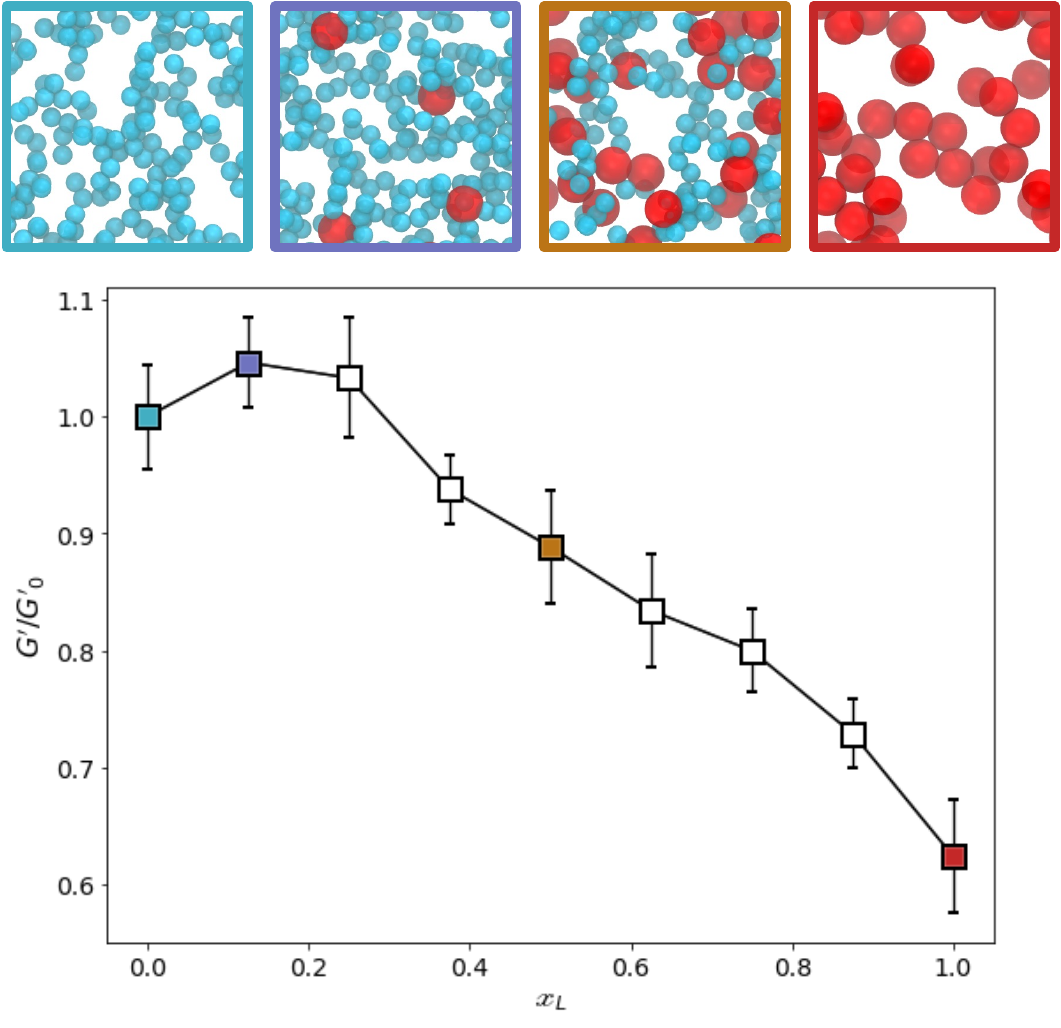}
 \caption{\textbf{Bimodal composition changes colloidal gel structure and mechanics.} The top row shows the structure at $x_L=0.0$, 0.125, 0.5, and 1.0, with small particles in cyan and large particles in red. The plateau storage modulus $G'$ is plotted for all compositions relative to $G'_0$, the storage modulus at $x_L=0.0$. Error bars represent the standard deviation of three independent measurements. The four visualized systems are marked on the plot in cyan, blue, orange, and red, respectively. The two monodisperse endpoints form similar structures, but the larger particles at $x_L=1.0$ produce a coarser network with a much weaker elastic response. In the inclusion regime, sparse large particles bond with many small neighbors, reinforcing a percolated small particle network and maintaining a high modulus. In the bimodal regime, this effect is lost: the two species intermix, coarsening the network and lowering the modulus toward the $x_L=1.0$ endpoint.}
 \label{fig:mechanics}
\end{figure*}

We compare the structure of multicomponent particulate gels made from particles with a size ratio of approximately 1:2. Network analysis is performed on experimentally tracked 3D particle positions in colloidal gels prepared at a constant total particle volume fraction of $\phi = 0.20$ and varying large particle volume fraction $\phi_L$. The data span nine large particle fractions, $x_L=\phi_L/\phi = 0.0$, 0.125, 0.25, 0.375, 0.5, 0.625, 0.75, 0.875, and 1.0, with particular emphasis on the inclusion regime at $x_L=0.125$ and the fully bimodal regime at $x_L=0.5$. Figure~\ref{fig:mechanics} shows how $x_L$ changes the structure and mechanics of these gels. The inclusion regime maintains a higher stiffness than the bimodal regime, as reported in our recent work.\cite{Zhuang2026_bimodalJoR} Note that this happens even though one eighth of the small particle volume has been replaced by large particles that, on their own, form a gel almost 40\% softer. In that work, we proposed that this stiffening comes from locally stabilizing structural hubs, where large particles form high-coordination contacts with neighboring small particles. These reinforced features form naturally at cluster--cluster boundaries, altering the mesoscale structure and the bulk mechanics. They also carry high EBC values, signaling their importance to bulk connectivity and mechanical response.

\begin{figure*} [th!]
 \centering
 \includegraphics[width=1\textwidth]{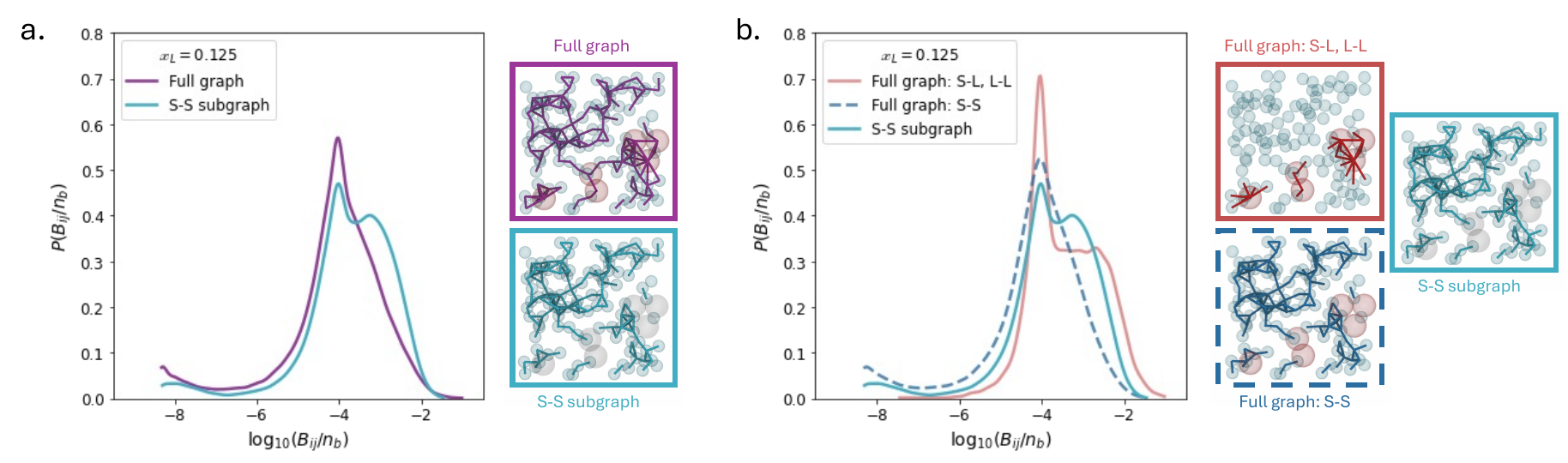}
 \caption{\textbf{EBC distribution in the inclusion regime.} All data are for the inclusion regime, $x_L=0.125$. (a) Distribution of EBC values in the full particle contact network (purple), compared with the distribution in the small-only (S-S) subgraph that remains after large particle bonds are discounted (teal). The schematics on the right show the structure of the corresponding networks. (b) Distribution of EBC values in the S-S subgraph compared with the portion of the full graph that involves inclusions (small--large, S-L, and large--large, L-L, contacts only, red) and the portion of the full graph that involves only small particles (blue). The schematics on the right compare the structure of the three corresponding networks.}
 \label{fig:subnets}
\end{figure*}

To test this picture, we examine the distribution of EBC values in the inclusion regime network at $x_L=0.125$. Previous work has shown that the highest EBC contacts in the quiescent network are the ones that preferentially deform and break during yielding.\cite{Mangal2024,Campbell2026_mirror} Comparing the EBC values of the full graph with those of the small-only (S-S) subgraph therefore lets us ask how the network would respond to the loss of these critical contacts during deformation and failure. Two sets of EBC values are calculated: one on the full particle contact network, and one on the S-S subgraph that remains after all large particles are removed. This approximates the loss of heterotypic and large--large contacts, which have previously been shown to carry the highest EBC values in the full network.\cite{Zhuang2026_bimodalJoR} Because EBC depends on system size, the values for each graph are normalized by the total number of possible bonds, $n_{b}=N_{p}(N_{p} - 1)/2$, where $N_p$ is the number of particles in that graph. The two distributions are shown in Figure~\ref{fig:subnets}a, along with schematics of the two graphs. The full graph shows a Gaussian-like distribution centered at $\log_{10}(B_{ij}/n_{b})\approx-4$, the most common order of magnitude for an EBC value in this network, which serves as a reference baseline. A slight change in slope on the right side of the peak reflects an excess of high EBC values. The S-S subgraph peaks at the same location but shows a much wider shoulder of high EBC values, with a second peak near $\log_{10}(B_{ij}/n_{b})=-3$. Thus, when the large particles are removed, the EBC values of the remaining small-particle network split into low- and high-centrality populations, and bulk connectivity comes to depend on a subset of critical S-S contacts.

Figure~\ref{fig:subnets}b further clarifies this picture by separating the full graph into its S-S portion and the portion that involves inclusions (S-L and L-L contacts). The inclusion contacts follow a distribution similar to the S-S subgraph, peaking at $\log_{10}(B_{ij}/n_{b})\approx-4$ with a long shoulder of high EBC values that approaches a second peak near $\log_{10}(B_{ij}/n_{b})=-2$. In contrast, the S-S portion of the full graph follows a more Gaussian distribution centered at $\log_{10}(B_{ij}/n_{b})\approx-4$, similar to the full graph as a whole. In this regime, 87.5\% of the particle volume comes from small colloids, so the large number of S-S contacts statistically dominates the overall EBC distribution. Nonetheless, the highest EBC values in the full graph are clearly concentrated in heterotypic and large--large contacts, in agreement with previous results. When these critical contacts are removed, EBC redistributes across the remaining network, and the S-S subgraph recovers a similar connectivity distribution that relies on a new set of high EBC pairs.

\begin{figure*} [th!]
 \centering
 \includegraphics[width=0.95\textwidth]{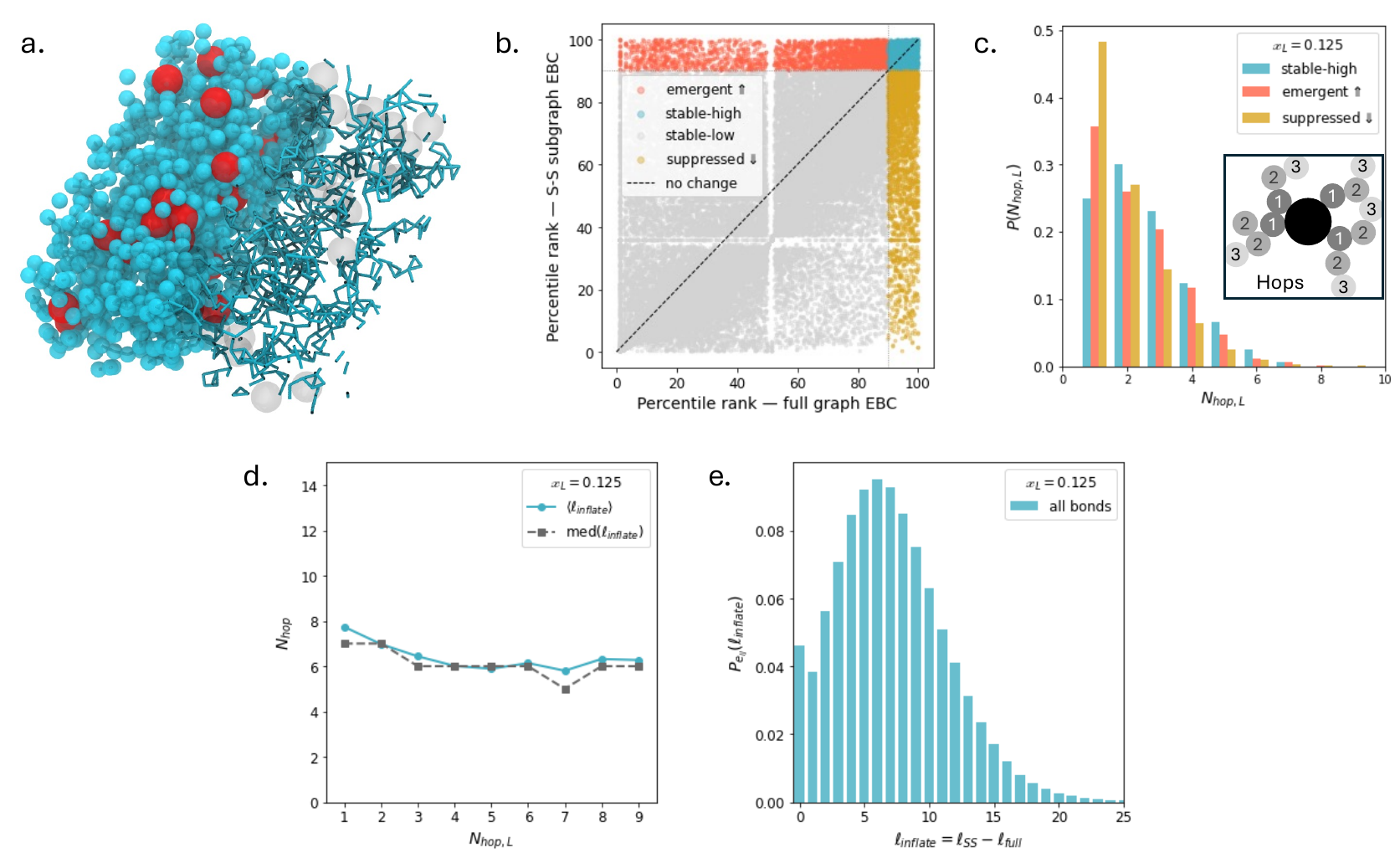}
 \caption{\textbf{Reorganization of the inclusion regime network after large particles are discounted.} All data are for the inclusion regime, $x_L=0.125$. (a) Particle network from 50\% of the imaged volume. The left half shows the tracked small (blue) and large (red) particles that form the full graph. In the right half, only the S-S bonds are drawn and the large particles are grayed out, revealing the dense S-S subgraph. (b) Classification scheme for comparing EBC values between the two networks. Each S-S edge falls into one of four categories. Stable low edges (gray) are in the bottom 90\% of EBC values in both networks. Stable high edges (teal) are in the top 10\% in both networks. Emergent edges (orange) have low EBC values in the full graph but enter the top 10\% in the S-S subgraph. Suppressed edges (yellow) are in the top 10\% in the full graph but lose significance in the S-S subgraph. (c) Distribution of stable high, emergent, and suppressed edges as a function of hop distance from the nearest large particle, $N_{hop,L}$. The inset shows schematically the difference between 1, 2, and 3 hops. (d) Mean (teal) and median (gray) number of additional hops, $N_{hop}$, needed for an $ij$ particle pair to stay connected in the S-S subgraph compared with its separation in the full graph, plotted against the proximity of particle $i$ to the nearest large particle, $N_{hop,L}$. (e) Full distribution of this change in hops, defined as the path inflation $\ell_{inflate} = \ell_{SS}-\ell_{full}$.}
 \label{fig:hops_0.125}
\end{figure*}

We follow this redistribution by isolating the top 10\% of EBC values in both the S-S subgraph and the S-S portion of the full network, and mapping one onto the other. Figure~\ref{fig:hops_0.125}a shows the particle network in 50\% of the imaged volume. The left half shows the tracked small and large particles connected by pairwise bonds to form the full graph. In the right half, the particles are hidden and only the S-S bonds are drawn, with the large particles grayed out, revealing the dense S-S subgraph. Figure~\ref{fig:hops_0.125}b shows how each S-S edge is classified into one of four categories. Stable low edges are in the bottom 90\% of EBC values in both networks and are therefore not significant to the mechanics or bulk connectivity of the system. Stable high edges are in the top 10\% in both networks and are critical to bulk connectivity with or without the inclusions. Emergent edges have low EBC in the full graph but enter the top 10\% in the S-S subgraph, gaining importance once the inclusions are gone. Conversely, suppressed edges are in the top 10\% in the full graph but lose their importance in the S-S subgraph.

We then locate the stable high, emergent, and suppressed bonds relative to the large particle inclusions. The distance between two particles in the network is defined as the number of ``hops,'' or edges, that separate them, as shown schematically in the inset of Figure~\ref{fig:hops_0.125}c. For example, a small colloid in direct contact with an inclusion is one hop away from it. If that colloid has a neighbor that does not touch the inclusion, this second particle is two hops away, and so forth. As expected, the hop analysis in Figure~\ref{fig:hops_0.125}c shows that the particles most affected by the loss of large particle contacts are the nearest neighbors of the inclusions: almost 50\% of the suppressed bonds are found one hop from a large particle, at $N_{hop,L}=1$. More surprisingly, the same nearest neighbors are also the particles that gain the most centrality, and the majority of stable high bonds are found within the first three hops. As such, even after the high EBC bonds attached to the inclusions are removed, most of the top 10\% of EBC values, including the stable high edges, stay in the same physical region of the network. This suggests that the S-S contacts near inclusions can readily take over the role of the large particle contacts once those fail.

Next, we quantify how much the network structure changes when the inclusion contacts are removed. We first restrict the dataset to particle pairs that remain connected in the S-S subgraph (97.3\% of the original S-S bonds). For each pair, we calculate the hop distance in the full network, $\ell_{full}(e_{ij})$, and in the S-S subgraph, $\ell_{SS}(e_{ij})$, and define the path inflation caused by removing the S-L and L-L contacts as $\ell_{inflate}(e_{ij})=\ell_{SS}(e_{ij})-\ell_{full}(e_{ij})$. Figure~\ref{fig:hops_0.125}d shows that both the mean and the median inflation stay nearly constant for particles up to at least nine hops from an inclusion, beyond which there are too few pairs at each $N_{hop,L}$ for reliable statistics. This shows that a fairly large region around each large particle was using it as a topological shortcut to reach other nearby particles. Without it, the same pairs require a detour of 5--6 more neighbors to stay connected. The full distribution of path inflation in Figure~\ref{fig:hops_0.125}e shows that the effect can be much larger, with some pairs needing 20 additional contacts to make up for the lost shortcut. This is exactly the kind of centrality that EBC is designed to measure, and it explains why so many of the bonds that involve inclusions carry high EBC values.

\begin{figure*} [th!]
 \centering
 \includegraphics[width=0.95\textwidth]{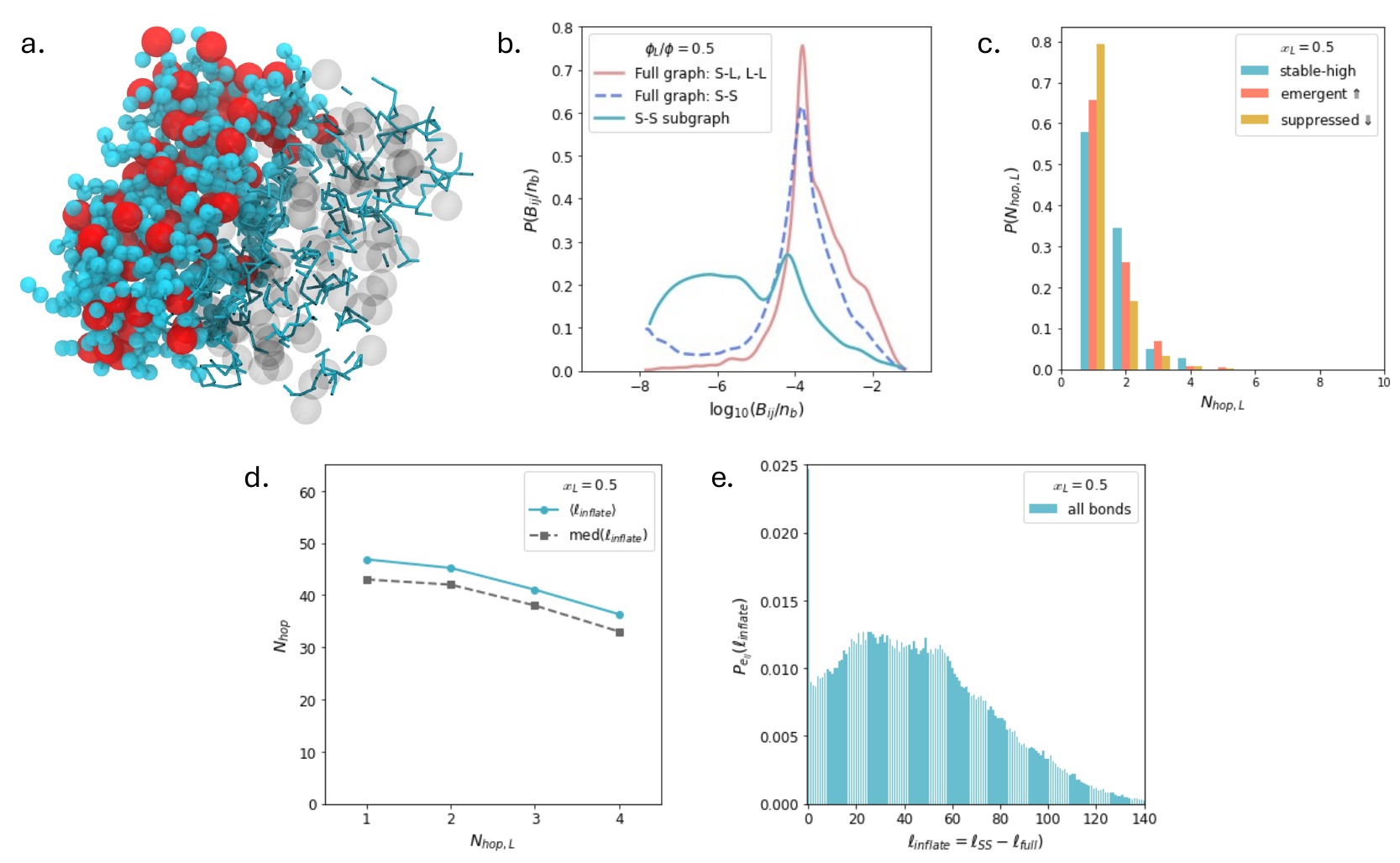}
 \caption{\textbf{Reorganization of the bimodal regime network after large particles are discounted.} All data are for the bimodal regime, $x_L=0.5$. (a) Particle network from 50\% of the imaged volume. The left half shows the tracked small (blue) and large (red) particles that form the full graph. In the right half, only the S-S bonds are drawn and the large particles are grayed out, revealing the sparse S-S subgraph. (b) Distribution of EBC values in the S-S subgraph compared with the portion of the full graph that involves inclusions (S-L and L-L contacts only, red) and the portion of the full graph that involves only small particles (blue). (c) Distribution of stable high, emergent, and suppressed edges as a function of hop distance from the nearest large particle, $N_{hop,L}$. (d) Mean (teal) and median (gray) number of additional hops, $N_{hop}$, needed for an $ij$ particle pair to stay connected in the S-S subgraph compared with its separation in the full graph, plotted against the proximity of particle $i$ to the nearest large particle, $N_{hop,L}$. (e) Full distribution of this change in hops, defined as the path inflation $\ell_{inflate} = \ell_{SS}-\ell_{full}$.}
 \label{fig:hops_0.5}
\end{figure*}

The fully bimodal regime, $x_L = 0.5$, reveals a very different network. Figure~\ref{fig:hops_0.5}a shows the particle network in 50\% of the imaged volume, with the full graph on the left and a much sparser S-S subgraph on the right. Figure~\ref{fig:hops_0.5}b compares the EBC distributions of the two portions of the full bimodal graph with that of the S-S subgraph. Contacts involving large particles now span a wider range of EBC values, although they still include considerably more high EBC values than the S-S portion of the graph. The sparse S-S subgraph, on the other hand, no longer has a high EBC shoulder and instead contains a large population of marginally connective contacts with low EBC values. This is likely driven by the intermixing of the two species shown in our previous work,\cite{Zhuang2026_bimodalJoR} where the L-L and S-S subgraphs of a truly bimodal system do not form independent, fully percolated networks and instead rely on heterotypic contacts for bulk connectivity. In this system, only 16.7\% of S-S pairs remain connected in the S-S subgraph. Despite this strong survivor bias, the subgraph still includes around 40\% of the original small particle population and a connected set of 665,552 bonds. We expect this subgraph to represent a set of interconnected branching clusters that link regions of large particles throughout the system, as visible in Figures~\ref{fig:mechanics} and \ref{fig:hops_0.5}a.

The hop analysis in Figure~\ref{fig:hops_0.5}c reflects the tenuous nature of this network. As in Figure~\ref{fig:hops_0.125}c, the majority of stable high, emergent, and suppressed bonds are located close to the large particles, but they are now concentrated in a narrow shell at $N_{hop,L}=1$. The consequences for the network, however, are very different. Figure~\ref{fig:hops_0.5}d shows that the path inflation is also localized around $N_{hop,L}=1$, but these pairs require almost 38 additional contacts to remain connected. The full distribution of path inflation in Figure~\ref{fig:hops_0.5}e is also much wider, with some pairs needing as many as 140 additional hops to make up for the lost shortcuts.

\begin{figure*} [th!]
 \centering
 \includegraphics[width=1\textwidth]{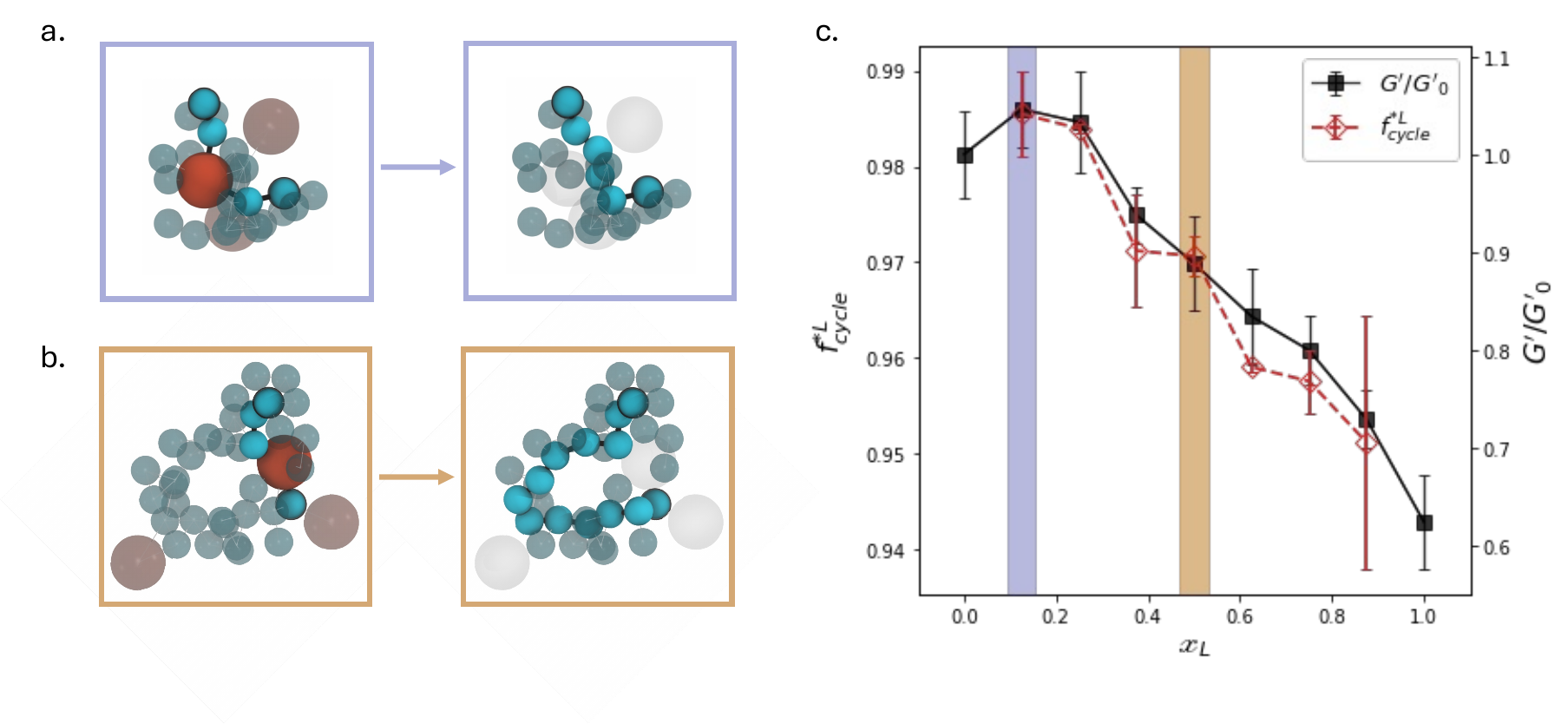}
 \caption{\textbf{Path inflation in the inclusion and bimodal regimes.} (a) Schematic of path inflation in the inclusion regime when large particle contacts are discounted. (b) The same schematic for the bimodal regime. (c) Fraction of large particle bonds that participate in cycles, $f^{*L}_{cycle}$, compared with the experimentally measured elastic modulus normalized by the modulus of the monodisperse small particle gel, $G'/G'_0$, across all compositions. Vertical bars highlight the inclusion regime ($x_L=0.125$, purple) and the bimodal regime ($x_L=0.5$, orange) shown schematically in (a) and (b).}
 \label{fig:inflation}
\end{figure*}

This change in the role of shortcuts is shown schematically in Figure~\ref{fig:inflation}. In both the inclusion and bimodal regimes, large particles act as topological shortcuts that support bulk network connectivity and carry high EBC values. Breaking these contacts leaves behind a reduced network whose long-range connectivity still relies on bonds near those original critical points. In the inclusion regime (Figure~\ref{fig:inflation}a), the shortcuts are local, so removing them has only a marginal effect on the network, and the remaining S-S subgraph stays robust. In the bimodal regime (Figure~\ref{fig:inflation}b), the shortcuts are distributed throughout the network, and removing them leaves a fractured network of long, tortuous, unsupported strands. We examine how these shortcuts are distributed across all compositions by calculating the fraction of S-L and L-L bonds that participate in topological cycles, $f^{*L}_{cycle}$, where a cycle is any closed loop in the quiescent network. Comparing this fraction with the measured elastic modulus in Figure~\ref{fig:inflation}c, we find that the drop in cycle participation closely mirrors the drop in elasticity. As the large particle shortcuts become global, they have fewer redundant contacts around them, and their removal has a greater effect on the structure and mechanics of the gel.

\begin{figure*} [th!]
 \centering
 \includegraphics[width=1\textwidth]{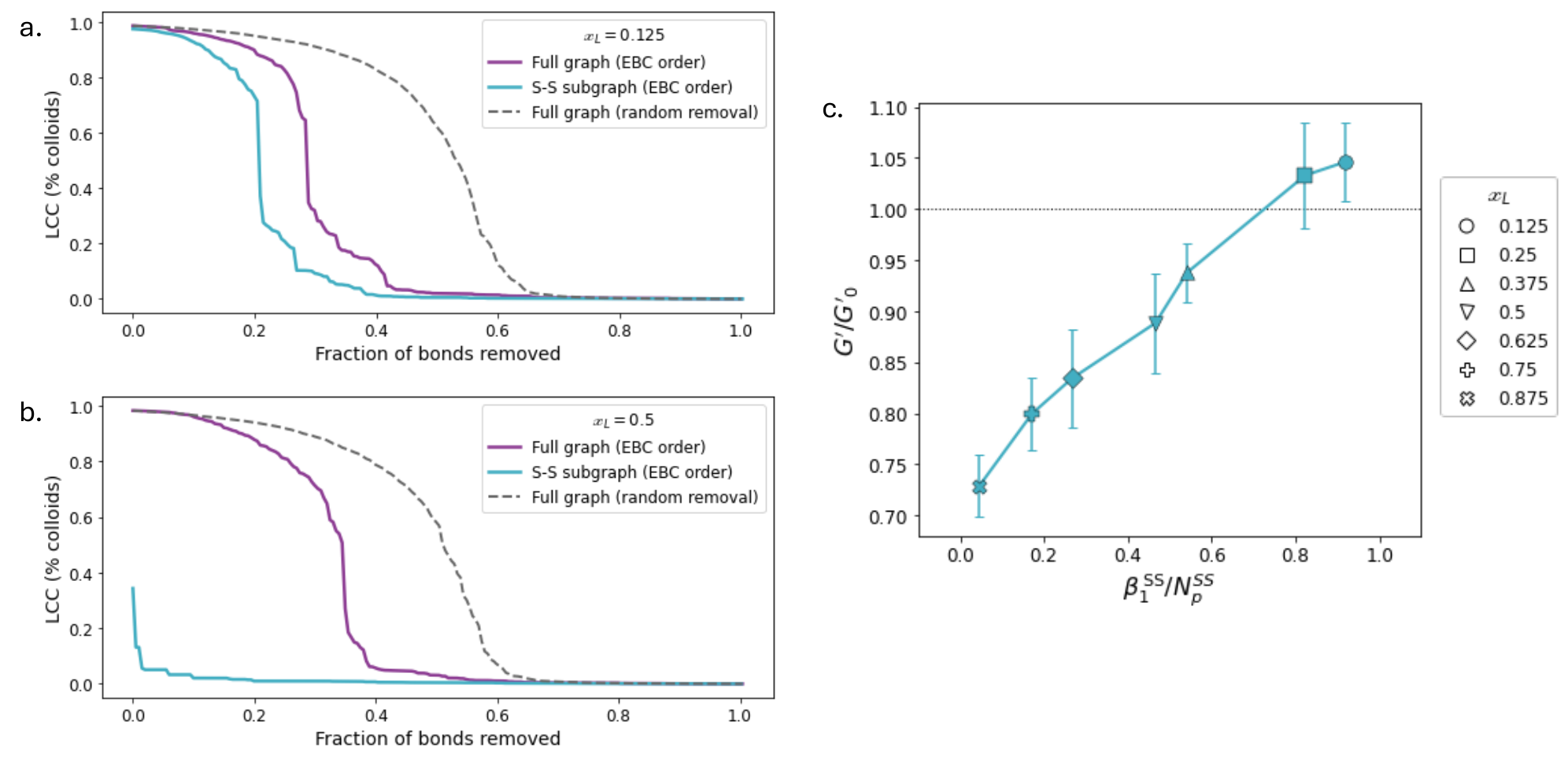}
 \caption{\textbf{Connectivity of the full graph and the S-S subgraph.} (a) Girvan--Newman analysis of the full graph in the inclusion regime ($x_L=0.125$), following the size of the largest connected component (LCC) as a fraction of the total number of colloids while edges are removed in order of EBC, from highest to lowest (purple). This is compared with the LCC size when the same fraction of edges is removed at random (gray), and with the LCC size of the S-S subgraph when the same fraction of its own edges is removed in order of EBC (teal). (b) The same comparisons for the bimodal regime ($x_L=0.5$). (c) First Betti number (cycle structure) of the S-S subnetwork normalized by the number of small particles, $\beta_1^{SS}/N_{p}^{SS}$, against the experimentally measured elastic modulus of each system, normalized by that of the monodisperse small particle gel.}
 \label{fig:double-net}
\end{figure*}

In the inclusion regime, we propose that the local nature of the shortcuts creates a reinforced double backbone within the network. Girvan--Newman analysis supports this picture.\cite{GirvanNewman2002} Here, bonds are removed sequentially in order of EBC, from highest to lowest, while monitoring the fraction of particles that remain in the largest connected component (LCC) of the network. Figure~\ref{fig:double-net}a shows that in the inclusion regime, both the full graph and the S-S subgraph have clear thresholds beyond which the LCC disintegrates: around the top 30\% of EBC bonds for the full graph, and around the top 20\% for the S-S subgraph. Both thresholds are well below that of random bond removal, confirming that high EBC bonds are among the most critical contacts for bulk connectivity. The bimodal regime behaves very differently (Figure~\ref{fig:double-net}b). The full bimodal graph stays connected until a slightly higher fraction of bonds is removed, around 35\%, but the S-S subgraph collapses almost immediately in the absence of large particle contacts. Girvan--Newman analysis is not a direct measure of gel mechanics. Nonetheless, it points to a clear topological difference between the two structures: in the inclusion regime, the small particle matrix is a connected backbone in its own right, while in the bimodal regime it is not.

Recent work has shown that the Betti-number topology of components, cycles, and voids in a gel network captures the multiscale features associated with gelation, rigidity percolation, and yielding,\cite{Smith2024} building on earlier topological measurements of force-chain structure in granular materials.\cite{Giusti2016} At the scale of particle bonds, stable topologies are dominated by cycles, counted by the first Betti number,
\begin{equation}
 \beta_1 = N_b - N_p + N_{cc}
\end{equation}
\noindent
where $N_b$ is the number of bonds (edges), $N_p$ is the number of particles (nodes), and $N_{cc}$ is the number of connected components. We find that the change in elastic modulus across the bimodal gels is well described by the first Betti number of the S-S subnetwork, normalized by the number of small particles (Figure~\ref{fig:double-net}c). This suggests that the comparative mechanics of a bimodal gel may be predicted from the loop structure of its small particle matrix alone.

\section{Conclusions}

We introduce a network-based topological framework that uses the localization of high edge-betweenness centrality (EBC) to describe how size-asymmetric attractive inclusions can mechanically strengthen an amorphous particulate gel. At a moderate size ratio of 1:2, large particle inclusions preferentially sit at the most critical positions of the bimodal network. Their contacts carry most of the highest EBC values, signaling their importance to bulk connectivity and to the features that drive multiscale elastic and plastic mechanics. By comparing the EBC distribution of the full contact network of an experimental colloidal gel with that of the small-only (S-S) subgraph that remains when large particle contacts are discounted, we show that the inclusions shape the global network structure. With or without them, most high EBC bonds stay concentrated in the same regions, meaning that the system has organized its strength around the topology of the inclusion bonds.

These inclusions act as topological shortcuts. Removing them lengthens the path between connected particles by several contacts, so that without inclusions the network must rely on longer paths to stay connected and mechanically stable. In the inclusion regime, this shortcut effect is local. As the fraction of large particles increases and the system becomes fully bimodal, the effect becomes global, there are fewer redundant paths to back up these critical contacts, and removing the shortcuts leaves only tenuous and highly tortuous paths through the S-S subgraph. Girvan--Newman analysis shows that global shortcuts slightly raise the fracture threshold of the full network; however, when the shortcuts are local, the threshold is comparable and the S-S subgraph forms a stable network on its own. The topology of this subgraph tracks the change in mechanical response across the seven mixed compositions studied here. The emergence of this second backbone reflects the role of inclusions as high-coordination structural hubs that localize many parallel, mechanically significant contacts. In other words, an inclusion strengthens a gel when the matrix around it can do without it. Overall, our results suggest that the mechanics of an amorphous particulate system may be predicted from the topology of either its high EBC shortcuts or the surrounding matrix, offering a framework loosely analogous to dislocation theory in crystalline materials. Because the analysis requires only particle positions and contacts, it can be applied directly to other particulate networks, including nanocrystal gels.\cite{Sherman2021,Green2022}

\section{Methods}

\subsection{Experiment}

Bimodal colloidal particles were prepared following the procedures described in full in our previous work.\cite{Zhuang2026_bimodalJoR} All chemicals were purchased from Sigma-Aldrich unless otherwise specified. Small colloids were synthesized with a diameter of 1.06 $\pm$ 0.027~µm, and large colloids were synthesized using modified core- and shell-growth conditions to produce a size ratio of approximately 2:1 relative to the small colloids.

The fluorescent cores were synthesized using a 45:55 volumetric ratio of 2,2,2-trifluoroethyl meth\-acry\-late (TFEMA, 3.21 mL small, 4.58 mL large) and tert-butyl methacrylate (tBMA, 3.93 mL small, 5.61 mL large). Fluorescence was incorporated by adding coumarin methacrylate (2.5 mL) to the small particles and Rhodamine B methacrylate (2.5 mL) to the large particles, with each dye synthesized according to Kodger et al.\cite{kodger_precise_2015} A non-fluorescent shell was grown on the core using the same TFEMA--tBMA ratios. Each core suspension (15 mL, 20 vol\% in methanol--water) was independently combined with 2-(2-bromoisobutyryloxy) ethyl acrylate (0.36 mL small, 0.51 mL large) in a methanol (155.4 mL)--water (11.9 mL) mixture, and polymerization was initiated with 2,2'-azobis(2-methylpropio\-nitrile) (AIBN, 0.076 g small, 0.10 g large) at 55~$^\circ$C for 16 h. Charged stabilizers were then grafted onto both sets of particles using a 1:1 molar ratio of 2-acrylamido-2-methyl-1-propanesulfonic acid sodium salt (SPAm, 1.89 mL) and N,N-dimethylacrylamide (DMA, 0.509 mL) in the presence of copper(I) chloride (0.028 g), copper(II) chloride (0.035 g), and hexa\-methyl\-triethylene\-tetramine (0.151 mL). In this step, the core--shell suspension (15 mL, 25~vol\% in methanol--water) and a sacrificial initiator, PEGini (0.217 mL, synthesized according to Kodger et al.\cite{kodger_precise_2015}), were added to a methanol (6.74 mL)--water (6.68 mL) mixture in large excess to regulate the overall chain growth statistics. The reaction proceeded for 6 h at room temperature.

The particles were suspended in a 75/25 wt\% glycerol--water mixture to closely match the refractive index and density. Stock solutions of the solvent with non-adsorbing polyacrylamide (PAM, $M_n$ = 150,000, $c^*$ = 9.93 mg/mL\cite{park_aqueous_2018}) and sodium chloride (NaCl) were prepared. For each sample, the stock solvent, polymer depletant, salt, and particle suspension were mixed in a vial to create a 0.25 mL suspension with a total particle volume fraction $\phi=0.20$, depletant concentration $c/c^*=0.6$, and 10 mM salt. Bimodal samples were prepared by varying the large particle volume fraction $\phi_L$ while keeping the total volume fraction constant at $\phi = \phi_S + \phi_L = 0.20$, where $\phi_S$ is the volume fraction of small particles. This produced nine samples with large particle fractions $x_L=\phi_L/\phi = 0.0$, 0.125, 0.25, 0.375, 0.5, 0.625, 0.75, 0.875, and 1.0. We define the inclusion regime sample as $x_L=0.125$ (a mixture of $\phi_S=0.175$ and $\phi_L=0.025$) and the bimodal regime sample as $x_L=0.50$ (a mixture of $\phi_S=0.10$ and $\phi_L=0.10$).

Each suspension was thoroughly homogenized using a vortex mixer and transferred to a custom glass chamber for imaging, where samples were left undisturbed for 1 h to gel. Our previous work\cite{Zhuang2026} showed that, at these synthesis conditions, the surface brush density imposes a non-central constraint on particle motion. This constraint produces ramified networks with thin strands and low average coordination numbers, $\langle Z \rangle \leq 3$. These structures were imaged using a confocal laser scanning microscope (FLUOVIEW FV-3000, Olympus) equipped with a 40$\times$ oil-immersion objective. To capture the three-dimensional (3D) structure, a series of two-dimensional (2D) images was collected at vertical ($z$) intervals of 0.25~µm, starting 5~µm above the coverslip and covering a total depth of 30~µm. The imaging window in $x$ and $y$ was 50 $\times$ 50~µm, and three independent $z$-stacks were collected at different locations for each sample.

\subsection{Network Analysis}

Gel microstructure was quantified using the Python-based particle tracking package TrackPy\cite{crocker_methods_1996, allan_soft-mattertrackpy_2025} to locate particle centers with subpixel accuracy. Small and large particles were identified separately from their respective fluorescence channels and labeled by type. These positions were used to construct the contact network of nearest neighbors, with a search distance set by the depletant radius of gyration and the confocal imaging resolution, as described previously.\cite{Zhuang2026_bimodalJoR} The networks were visualized with VMD\cite{humphrey_vmd_1996} and compared with the confocal data for validation.

For each sample, two graph representations were created from the contact network: a full graph that includes all particles, and a subgraph made of small particles only. In each graph, the edge-betweenness centrality (EBC) was calculated for all edges. EBC is the sum, over all node pairs, of the fraction of shortest paths between them that pass through a given edge. It therefore measures how many $ij$ pairs rely on that edge to stay connected, and a high EBC value indicates that an edge is central to the connectivity of many pairs in the system. EBC was first proposed as part of the Girvan--Newman algorithm\cite{GirvanNewman2002} for identifying communities in a network by removing its most central edges. For an edge $e_{ij}$, the EBC value, $B_{ij}$, is calculated as
\begin{equation}
B_{ij} = \sum_{a \neq b} \frac{\sigma(a,b|e_{ij})}{\sigma(a,b)}
\label{eq:edge-betweenness-ch6}
\end{equation}
where $\sigma(a,b)$ is the total number of shortest paths connecting the node pair $(a,b)$, and $\sigma(a,b|e_{ij})$ is the number of those paths that pass through the edge $e_{ij}$.

\section*{Author Information}

\noindent\textbf{Corresponding Author:} Safa Jamali, Department of Mechanical and Industrial Engineering, Northeastern University, Boston, MA 02115, USA. Email: s.jamali@northeastern.edu

\noindent\textbf{Notes:} The authors declare no competing financial interest.

\section*{Acknowledgments}

Financial support for this study was provided to S.J. and A.M. by the National Science Foundation (PMP-2025613) and to R.A.C. and S.J. by NASA ROSES FINESST (80NSSC23K0015). Computational resources were provided by the Massachusetts Green High-Performance Computing Center in Holyoke, MA.

\renewcommand{\refname}{References}

\end{document}